\documentclass[twocolumn,aps,prc,superscriptaddress,floatfix,amsmath,amssymb]{revtex4-2}

\usepackage{epsfig}

\begin{document}

\title[Study of the astrophysical S-factor and the rate of  proton radiative capture by $^{20}$Ne reaction with the use of ab initio based approach]{Study of the astrophysical S-factor and the rate of proton radiative capture by $^{20}$Ne reaction with the use of ab initio based approach}

\author{D. M. Rodkin}
\email{rodkindm92@gmail.com}
\affiliation{Dukhov Research Institute for Authomatics, 127055 Moscow, Russia}
\affiliation{RUDN University, 6 Miklukho-Maklaya St, Moscow, 117198, Russia}
\affiliation{Skobeltsyn Institute of Nuclear Physics of Lomonosov Moscow State University, Moscow, 119991, Russia}

\author{Yu. M. Tchuvil$'$sky}
\affiliation{Skobeltsyn Institute of Nuclear Physics of Lomonosov Moscow State University, Moscow, 119991, Russia}

\date{\today}

\begin{abstract} The theoretical study of proton radiative capture by $^{20}$Ne reaction with the use of ab initio based Cluster Channel Orthogonal Functions Method was performed. In the framework of this investigation astrophysical S-factor from E=0 to 1.2 MeV and reaction rate up to 0.5 GK were obtained. The influence of individual bound states, resonances, and electromagnetic transitions in $^{21}$Na on the values of the astrophysical S-factor and the reaction rate of $^{20}$Ne(p, $\gamma$)$^{21}$Na reaction was analyzed in the framework of this study. The results significantly refine the generally accepted estimates of these reactions rate in the low-temperature region. 

\end{abstract}


\maketitle

\section{Introduction}\label{sec1}

The development of modern ab initio approaches has significantly increased the reliability of theoretical studies of the characteristics of p-shell nuclei and reaction cross-sections involving them. It is especially important for nuclei that are difficult to measure in experiments but are essential for astrophysics. These approaches are based on new capabilities provided by modern high-performance supercomputers calculation methods and on the use of realistic NN- and NNN-potentials. These potentials are obtained using Chiral Effective Field Theory (CEFT)  \cite{cheft1, cheft2, cheft3} by fitting the nucleon-nucleon scattering and other two- and three-nucleon data. In this work, we use the NN-potential Daejeon16 \cite{cheft1}, which is constructed using N$^3$LO limitation of CEFT and is well proved for calculating the
spectra of nuclei with mass A $\leq$ 16, their sizes, and other characteristics.
 The results of the first successful application of the Daejeon16 interaction calculations of properties of sd-shell nuclei are presented in Ref. \cite{dj16-sd}.

There is a large number of ab initio methods describing nuclear structure. Among these methods, the No-Core Shell Model (NCSM) \cite{ncsm1} is the most universal and, as a consequence, widely used, in particular because it represents a development of the standard shell model (SM) \cite{SM} and can be implemented using widely available computational codes.

The NCSM is not adapted for direct description of nuclear reactions and cluster and asymptotic properties of nuclear states. For these purposes, various methods have been developed. In the scientific literature, the most developed are considered to be methods combining NCSM and RGM, namely NCSM/RGM -- No-Core Shell Model / Resonating Group Method \cite{ncsmrgm1} and No-Core Shell Model with Continuum (NCSMC) \cite{ncsmc1}. However, these approaches are not widely applicable; in particular, studying processes with more than two open channels, reactions with clusters heavier than tritium, and reactions proceeding through highly excited resonances turn out to be difficult for such methods. These approaches, recently, cannot be exploited in studies of sd-shell nuclei because of their extremely high complexity.

For this reason, the authors have developed a new approach the Cluster Channels Orthogonal Functions Method (CCOFM) \cite{our1}. This method is created for the calculation of ANCs (asymptotic normalization coefficients) of bound states and reduced partial widths amplitudes (RPWA) of resonance states decay into various closed and open cluster channels. It uses A-nucleon solutions of NCSM and, unlike NCSMC, it is based on a procedure for projecting them onto antisymmetrized products of internal fragment wave functions and function of their relative motion.

The opportunity of calculating ANCs and RPWAs within CCOFM made it possible to develop an algorithm for using ab initio calculated quantities in theoretical studies of resonant nuclear reactions, since the cross-sections of these reactions in R-matrix theory are expressed through ANCs and RPWAs.

Previously, this algorithm was successfully used to study elastic neutron scattering from $^9$Be \cite{our2} and to obtain cross-sections of resonant nuclear reactions proceeding through the compound nucleus $^8$Be --- \cite{our3, our4}. This approach was also used to calculate cross-sections of proton radiative capture reactions in the hot pp-process -- $^7$Be(p, $\gamma$)$^8$B \cite{our-7Bep} and $^8$B(p, $\gamma$)$^9$C \cite{our-8Bp}.

Nuclei of sd-shell represent significantly more difficult objects for theoretical investigation due to the fact that with an increase in the number of nucleons, the size of the functional basis consisting of A-nucleon Slater determinants grows factorially. However, as calculations have shown, for ground and low-lying excited states of nuclei, quantities such as ANCs converge well, which allows their use in computations of radiative capture reaction cross-sections in a wide range of nuclei masses.

Among the reactions involving nuclei of the beginning of the sd-shell, the reactions of the Ne-Na cycle are of particular interest. This cycle occurs in the interior of massive stars, as well as during supernova explosions. It plays a key role in the synthesis of neon and sodium isotopes. The $^{20}$Ne(p, $\gamma$)$^{21}$Na and {20}$Ne(p,2\gamma$)$^{21}$Na reactions are the
first and slowest in the Ne-Na cycle, that is why their cross-sections determine the nucleosynthesis rate. The experimental determination of the radiative capture cross-section of inclusive $^{20}$Ne(p, X$\gamma$)$^{21}$Na at low energies is greatly complicated by the large Coulomb barrier and is known only at proton energy $\geq$ 360 keV  \cite{data-1975, data-2018}. Consequently, to study the characteristics of the reaction $^{20}$Ne(p, X$\gamma$)$^{21}$Na, a hybrid experimental-theoretical approach was previously used \cite{Mukhamedzhanov}. It is based on extracting ANCs from cross-sections of corresponding transfer reactions followed by calculating the astrophysical S-factor of the discussed process. In Ref. \cite{Mukhamedzhanov} ANCs of $^{21}$Na low-lying states were extracted from the cross-section of the reaction $^{20}$Ne($^3$He, d)$^{21}$Na in the framework of the distorted wave Born approximation (DWBA). However, analysis of experimental data in the DWBA approach implies introducing fitting parameters for optical potentials and a number of other phenomenological parameters, so it is difficult to call the values obtained in this way experimentally obtained.

Thus, using CCOFM based on NCSM obtained wave functions for $^{20}$Ne and $^{21}$Na to calculate ANCs of bound states in proton channels and compute radiative capture cross-sections for a proton on $^{20}$Ne at low energies looks quite justified.

\section{Formalism for calculation of spectroscopic factors and asymptotic characteristics of bound and resonance states of nuclei and widths of electromagnetic transitions between them}\label{sec2}

The groundwork of our approach is the NCSM. In this model, the A-nucleon non-relativistic stationary Schrodinger equation is solved on the basis of A-nucleon Slater determinants (SDs), where single-particle wave functions contained in A-nucleon SDs are oscillator functions. 

The oscillator basis is chosen because in this basis the center-of-mass motion of nucleus is easily separated as a whole. This basis is complete, that is, any A--nucleon antisymmetric function can be expanded in this basis. But this basis is infinite, so a basis truncation is used, usually chosen as $\sum\limits_{i} (2 n_{i} + l_{i}) \le N_{min} + N^{*}_{max}$, where $N_{min}$ is the minimum possible total number of oscillator quanta of the A-nucleon system. 

In NCSM framework the solution of the A--nucleon Schrodinger equation $\hat H \psi = E \psi$ reduces to finding the eigenfunctions and eigenvalues of a strongly sparse matrix $<\Psi^A_{i}|\hat H|\Psi^A_{j}>$. The matrix dimension reaches a value of $ 10^{10-11}$, and the number of non-zero elements reaches $10^{14-15}$. Finding the eigenfunctions and eigenvalues of this matrix cannot be accomplished by the direct diagonalization method; iterative algorithms such as the Lanczos algorithm\cite{lancz} are used.

Let us briefly present the CCOFM algorithm; it includes two stages. In the first stage, a cluster form factor (CFF) --- the projection of the wave function of the nuclear state under study, onto the basis of orthonormalized A-nucleon channel functions --- is constructed:

$$\Phi^{c_\kappa}_A(\rho)=$$
\begin{equation}
\langle \Psi _{A}|\hat N^{-1/2}\hat A\{\Psi^{\{k_1\}} _{A\,_1} \Psi^{\{k_2\}}
_{A\,_2}\frac{\delta(\rho-\rho')}{\rho'^2}Y_{l} (\Omega)\} _{J_c,M_JT}\rangle ,\label{eq1}
\end{equation} 
where $\Psi _{A}$, $\Psi _{A_1}$, $\Psi _{A_2}$ are the wave functions of the original nucleus and the fragments, $\hat A$ is the antisymmetrization operator, and $\hat N$ is the exchange (normalizing) kernel operator, which has the form:

$$\hat N(\rho', \rho'')=\langle \hat A\{\Psi^{\{k_1\}} _{A\,_1} \Psi^{\{k_2\}}
_{A\,_2}\frac{\delta(\rho-\rho')}{\rho'^2}Y_{l} (\Omega)\} _{J_c,J,M_J,T}|\times$$
\begin{equation}
|\hat A\{\Psi^{\{k_1\}} _{A\,_1} \Psi^{\{k_2\}}
_{A\,_2}\frac{\delta(\rho-\rho'')}{\rho''^2}Y_{l} (\Omega)\} _{J_c,J,M_J,T}\rangle.\label{eq2}
\end{equation} 

The representation of the generalized relative motion function as an expansion in oscillator functions:
\begin{equation}
[\delta(\rho-\rho')/\rho'^2]Y_{lm} (\Omega)=\sum\limits_n\varphi _{nlm} (\vec \rho )\varphi _{nlm} (\vec \rho^{'} )\label{eq3}
\end{equation}
allows one to express the CFF as an expansion in the oscillator basis:

\begin{equation}
\Phi^{c_\kappa}_A(\rho)=\sum\limits_k\varepsilon^{-1/2} _{\kappa,k}\sum\limits_{n, n'}B_{nl}^k B_{n'l}^{k}
C_{AA_1A_2}^{n'l}\varphi _{nl} (\rho ) \label{eq4}
\end{equation}
where

\begin{equation}
\,f_l^k (\rho)  = \sum\limits_n {B_{nl}^k \varphi _{nl} (\rho )} \label{eq5}
\end{equation}
and $\varepsilon _{\kappa,k}$ -- are the eigenvectors and eigenvalues of the exchange kernel matrix ($\hat N$), while the coefficients $C_{AA_1A_2}^{nl}$ have the form

\begin{equation}
C_{AA_1A_2}^{nl} = \langle \hat A\{\Psi^{\{k_1\}} _{A_1} \Psi^{\{k_2\}} _{A_2} \varphi _{nl}
(\rho ) \} | \Psi _{A} \rangle 
\label{eq6}
\end{equation}

The formalism of the discussed approach is presented in greatest detail in Ref. \cite{our1}. 

The spectroscopic factor (SF) is defined as the norm of the CFF for the channel $c_\kappa$ under discussion; it is expressed as

$$S_l^{c_\kappa}  = \int {|\Phi^{c_\kappa}_A(\rho)|^2 } \rho ^2 d\rho =$$
\begin{equation}
  = \sum\limits_k {\varepsilon _k^{ - 1} \sum\limits_{nn'} {C_{AA_1A_2}^{nl} }
C_{AA_1A_2}^{n'l} B_{nl}^k } \;B_{n'l}^k . \label{eq7}
\end{equation}

The CFF is the most informative characteristic of a cluster channel. Therefore, in CCOFM it is the CFF that is used to calculate the asymptotic properties of states under study, while the SF is used to single out the dominant channels against a multitude of other insignificant ones. 

In the second stage we use the procedure of logarithmic matching of the CFF with the asymptotic WF of the corresponding open decay channel: 

\begin{equation}
\Xi_l ( \rho)  = \frac{(F^2_l (\eta, k \rho) + G^2_l (\eta, k \rho))^{1/2}}{k \rho}, \label{eq8}
\end{equation}
for obtaining the matching radius $\rho_m$.
.

The width of the partial decay channel is obtained using an expression analogous to that used in traditional R-matrix theory: 

\begin{equation}
\Gamma_{c_{\kappa}} = \frac{\hbar^2}{\mu_c k_0} \Xi_l ( \rho_{m})^{-2}(\Phi _A^{c_\kappa} (\rho_{m} ))^2. \label{eq9}
\end{equation}

The reduced partial width amplitude (RPWA) width is expressed through the value of the CFF at the matching point as 
\begin{equation}
\gamma_{c_{\kappa}} = \left( \frac{\hbar^2 \rho_m}{2 \mu_c} \right)^{1/2} \Phi_A^{c_{\kappa}}(\rho_m).\label{eq10}
\end{equation}

In calculations within the R-matrix theory, the sign of the RPWA is also needed, which is determined by the sign of the CFF at the matching point  $\Phi_A^{c_{\kappa}}(\rho_m)$.

The asymptotic normalization coefficient $A^{c_\kappa}$ is defined by the same matching procedure of the CFF with the Whittaker function  $W_{-\eta,l+1/2}(2k\rho)$   in approximately the same range of distances and is equal to 

\begin{equation}
A^{ch, l}= \rho_{m} \Phi _A^{c_\kappa} (\rho_{m} )/W_{-\eta,l+1/2}(2k \rho_{m}). \label{eq11}
\end{equation}

The real possibility of obtaining ANCs and RPWAs of decay channels within CCOFM makes it possible to develop methods of using ab initio obtained quantities in nuclear reaction theory, since the cross sections of resonance reactions in R-matrix nuclear reaction theory are also expressed through ANCs and RPWAs. 

In the dynamics of radiative capture reactions, the ANC plays a dual role. The total transition matrix element for proton radiative capture can be expressed as a sum of internal (resonance) and external (direct) matrix elements:

\begin{equation}
T_{ch}^{J}= T_{ch}^{J, int} + T_{ch}^{J, ext}. \label{eq12}
\end{equation}
 
For external transition matrix element of $E\lambda$ multipolarity, the amplitude $R^{EC}_{c_\kappa, l, \lambda}$ is directly proportional to the value of the ANC of the bound state and it also depends on the phase shift $\delta^{ch}$:

$$ R^{EC}_{c_\kappa, l, \lambda}= A^{c_\kappa, l}\int_{\rho_{m} }^{\infty} dr r^{\lambda} [ F_{l} (\eta, k r) cos \delta^{ch}  + $$
\begin{equation}
+ G_{l} (\eta, k r) sin \delta^{ch} ] \cdot W_{-\eta,l+1/2}(2k_{f} r), \label{eq13}
\end{equation}
while the external transition matrix element is expressed throw the amplitude $R^{EC}_{c_\kappa, l_f, \lambda}$ as: 

$$  T_{ch}^{J, ext} = -i e \Omega_{ch} \sqrt{\frac{8(2\lambda + 1)(\lambda + 1)}{\lambda \hbar}} \frac{k_{\gamma}^{\lambda + 1/2}}{(2\lambda + 1)!!} $$
\begin{equation}
\sum_{l_f} \frac{i^{l+\lambda-l_f}}{v^{1/2}}C_{l0\lambda 0}^{l_f0} U(\lambda l_f J s; l J_f) R^{EC}_{c_\kappa, l_f, \lambda}, \label{eq14}
\end{equation}
where $\Omega_{ch}$ is the ratio between the incoming and outgoing waves of the continuum-spectrum solution, according to the R-matrix theory, $C_{l0\lambda 0}^{l_f0}$, $U(\lambda l_f J s; l J_f)$ are Clebsh-Gordan and Rakah coefficients respectively. The direct radiative capture mechanism also occurs via the weakly bound states. 

On the other hand such states represent subthreshold resonances whose width can be defined using ANCs as:

\begin{equation}
\begin{split}
\Gamma^{subth}(E)= \frac{\hbar^2 k^2 \rho_{m}}{\mu_c k} (F^2_l (\eta, k \rho) + G^2_l (\eta, k \rho))^{-1} \\ W^2_{-\eta,l+1/2}(2k_0 \rho_{m}) |A^{ch, l}|^2 \label{eq15}
\end{split}
\end{equation}
where $k_0 = \sqrt{2 \mu_c c^2 E_{res}} / (\hbar c)$.

Typically, at very low proton energies, the mechanism of resonant capture into a weakly bound subthreshold state dominates; therefore, in such cases the radiative capture cross section can be expressed quite simply \cite{akram} in terms of the corresponding widths:

\begin{equation}
\sigma_{\gamma, c_\kappa, l} (E) = (2l+1)\frac{\pi}{k^2} \frac{\Gamma_{\gamma} \Gamma^{subth}_{c_\kappa, l}}{(E+E_f)^2 + \Gamma_{tot}^2/4},
 \label{eq16}
\end{equation}
where, in almost all such cases, the relation $\Gamma_{tot}\simeq \Gamma^{subth}_{c_\kappa, l}$ holds.

There are many computer implementations of R-matrix theory. The formulated problem is most easily solved using the R-matrix code AZURE2 \cite{azure}.

In this work, the WFs of $^{21}$Na and $^{20}$Ne are calculated within the standard M-scheme NCSM on the full basis of SDs with the truncation parameter N$^*_{max}$. The NCSM computations are performed using the well-known shell-model code Bigstick \cite{bigstick}. 

In our previous work \cite{our2}, it was shown that for deep sub-barrier resonances even a moderate deviation of the calculated resonance energy from the experimental one often leads to dramatic, sometimes by several orders of magnitude, changes in the calculated values of resonance nuclear reaction cross sections. On the other hand, the accuracy of NCSM computations even for p-shell nuclei does not exceed several hundred keV; for sd-shell nuclei it is  lower due to the limitations imposed by the rapid growth of the SD basis dimension. This circumstance requires introducing experimental values of resonance energies into the calculation of decay widths. We note that theoretical groups performing similar ab initio studies of decay processes of light nuclei also use this procedure in similar situations. In the literature, this has become known as NCSMC-pheno \cite{ncsmc-pheno}. 

The widths of electromagnetic decays can be obtained using the NCSM by the computations of one-body transition densities (OBTD).
Similarly to partial decay widths for resonances located deep below the barrier, the probabilities of electromagnetic transitions strongly depend on the binding energies of the final and initial states. Thus, experimental values of resonance energies (if they are known) should also be introduced into the study of electromagnetic transitions. 

The combination of ANCs of subthreshold states, RPWAs of resonance states, and widths of electromagnetic transitions makes it possible within the R-matrix model to calculate radiative capture cross sections taking into account both the amplitude of direct capture to bound states and the amplitude of resonance capture to low-lying above-threshold and shallow subthreshold resonances.

\section{Properties of low-lying levels of  $^{21}$Na and $^{20}$Ne}

The nuclei of the sd-shell are difficult subjects for NCSM studies. Let us demonstrate that using the example of the $^{21}$Na. In this case, the following is required: for N$^{*}$ = 0 -- 1 935 SDs, for N$^{*}$ = 2 -- 1 469 747 SDs, for N$^{*}$ = 4 -- 194 969 345 SDs, for N$^{*}$ = 5 -- 1 614 178 727 SDs, for N$^{*}$ = 6 -- 11 446 167 296 SDs.

Such rapid growth of the basis set precludes the possibility of any reasonably accurate calculation of total binding energies (TBEs) for $^{21}$Na and $^{20}$Ne nuclei. For positive-parity levels we carry out studies up to N$^{*}_{max}=4$, and for negative-parity states -- with N$^{*}_{max}$=5. NCSM computations were performed for a wide range of values of the parameter $\hbar \omega$ = 10 -- 20 MeV.  But for all $\hbar \omega$ values TBEs are far from experimental ones. For the ground state 0$^{+}_{1}$ of $^{20}$N the total binding energy E$_{th}$ = 154.67 MeV, while the experimental one E$_{exp}$ = 160.64 MeV. For the ground state 3/2$^{+}_{1}$ of $^{21}$Na E$_{th}$ = 157.92 MeV, while E$_{exp.}$ = 163.07 MeV. At the same time, the differential quantity —- the proton separation energy in  $^{21}$Na $S_p$ -- is reproduced in NCSM computations with the error $\Delta S_p$ = 0.813 MeV. The magnitude of this deviation is close to the same values characteristic of results obtained using the NCSM for nuclei in the second half of the p-shell. 

The behaviour of other differential quantities -- such as the excitation energies of positive-parity levels, their sequence, and the typical magnitude of their deviations from experimental data -- also differ little from the behaviour characteristic of the low-lying levels of p-shell nuclei. 
For the $^{21}$Na nucleus low-laying (including all those that contribute to the proton radiative capture cross section) states that is demonstrated by Table 1. 
This provides grounds for hoping that the wave functions of such states can be reproduced with sufficient reliability within the framework of the NCSM. 
At the same time, for the reasons presented above, in order to calculate the ANCs more accurately, we use experimental energy values for the levels under discussion -- that is, the NCSM-pheno procedure.

Despite the use of a larger basis, the precision of TBEs of negative parity states turns out to be essentially lower -- for 1/2$^{-}_{1}$ of $^{21}$Na E$_{th}$ = -151.76 MeV, while E$_{exp.}$ = -160.27 MeV. As a result, all excitation energy values for the negative-parity levels turn out to be more than 3 MeV higher than the measured values. In this regard, the quality of the description of the wave functions for negative-parity states, as well as the matrix elements for electromagnetic transitions between them, is highly questionable. Nevertheless, we employ these wave functions to obtain rough -- yet, as we shall demonstrate below, useful -- estimates of the influence of the $1/2^-$ state on the proton radiative capture by $^{21}$Na reaction rate.

\begin{table}
\caption{Theoretical and experimental spectra and excitation energies (MeV) of lowest positive and negative parity states of $^{21}$Na nucleus.}

\begin{tabular}{|c c|c c|}
\hline\hline \multicolumn{4}{|c|}{$^{21}$Na positive parity states}\\
\hline
J$^{\pi}_{theor.}$ & E$^{*}_{theor.}$  & J$^{\pi}_{exp.}$ & E$^{*}_{exp.}$   \\
\hline
\textbf{3/2$^{+}_{1}$} & \textbf{0.000} & \textbf{3/2$^{+}_{1}$} & \textbf{0.000} \\
\hline
\textbf{5/2$^{+}_{1}$} & \textbf{0.682} & \textbf{5/2$^{+}_{1}$} & \textbf{0.331} \\
\hline
7/2$^{+}_{1}$ & 1.951 & 7/2$^{+}_{1}$ & 1.716 \\
\hline
9/2$^{+}_{1}$ & 3.435 & (9/2, 5/2) & 2.829  \\
\hline
\textbf{1/2$^{+}_{1}$} & \textbf{3.789} & \textbf{1/2$^{+}_{1}$} & \textbf{2.424}\\
\hline
\multicolumn{4}{|c|}{$^{21}$Na negative parity states} \\
\hline
\textbf{1/2$^{-}_{1}$}  & \textbf{6.16} & \textbf{1/2$^{-}_{1}$} & \textbf{2.80} \\
\hline
5/2$^{-}_{1}$  & 7.045 & 5/2$^{-}_{1}$  & 3.865 \\
\hline
3/2$^{-}_{1}$  & 7.052 & 3/2$^{-}_{1}$  & 3.681 \\
\hline
\multicolumn{4}{|c|}{$S_{p, theor.}$ = 3.244 MeV; $S_{p, exp.}$ = 2.431 MeV} \\
\hline\noalign{\smallskip}
\end{tabular}
\end{table}

As we demonstrated above, ANC calculations are a key element in the study of radiative capture reactions at low energies. The essence of our approach lies in the direct ab initio calculation of the asymptotic normalization coefficients. Computations of ANCs for the ground state 3/2$^{+}_{1}$ were performed for the experimentally known proton binding energy E$_p$ = -2.431 MeV. These coefficients for different values of $\hbar \omega$ and N$^*_{max}$ parameters are presented in Table 2.

\begin{table}
\caption{ANCs and SFs of the ground state 3/2$^{+}_{1}$ of $^{21}$Na for the $^{20}$Ne + p decay channel with l=2 and S=1/2. }
\begin{tabular}{|c|c|c|c|c|c|c|c|}
\hline\hline
 & \multicolumn{4}{|c|}{$A_{th}^{l,J_c}$}  &  \multicolumn{3}{|c|}{SF$_{th}^{l,J_c}$}  \\
\hline
$\hbar \omega / N^*_{max}$ &  0 &  2 &  4 & extrap. & 0 &  2 &  4  \\
\hline
12.5 & 0.273 & 0.326 & 0.343 & 0.368 & 0.0121 & 0.0163 & 0.0175  \\
\hline
15.0  & 0.208 & 0.265 & 0.285 & 0.335 & 0.0112 & 0.0154 & 0.0166  \\
\hline
17.5 & 0.167 & 0.227 & 0.249 & 0.318 & 0.0105 & 0.0147 & 0.0157  \\
\hline
20.0  & 0.138 & 0.195 & 0.218 & 0.301 & 0.0097 & 0.0136 & 0.0147  \\
\hline
\end{tabular}
\end{table} 

As mentioned above, due to the rapid growth of the SD basis with increasing N$^{*}_{max}$, the calculations for positive parity states were carried out only up to N$^{*}_{max}$ = 4. 

It should be noted that the values of ANCs and SFs presented in Table 2 demonstrate tendency to converge, but to refine the results an extrapolation procedure to the infinite oscillator basis was performed, previously implemented in \cite{our-7Bep}. In that work ANCs were approximated by an exponential form for each selected value of $\hbar \omega$ -- 

\begin{equation}
ANC(N^*_{max})=ANC(\infty)\cdot (1-\alpha \cdot e^{-\beta N^*_{max}}),
\label{eq17}
\end{equation}
where $\alpha$, $\beta$ are fitting parameters.  As a result, the extrapolated value of the ANC for the ground state 3/2$^{+}_{1}$ of $^{21}$Na decaying to the $^{20}$Ne + p channel with $l$=2 and S=1/2, averaged over the presented set of $\hbar \omega$ values, turns out to be equal to 0.352 $\pm$ 0.056 fm$^{-1/2}$. The value of the spectroscopic factor can be estimated by averaging the obtained results for maximal available value of N$^{*}_{max}$. It is equal to 0.0168 $\pm$ 0.0018.

In a similar way, theoretical estimates of ANCs and SFs can be obtained for other low-lying levels of $^{21}$Na. These results are given in Table 3. Let us point out, for the sake of accuracy, that the uncertainties in the values of asymptotic characteristics take into account only the incompleteness of the oscillator basis and do not include inaccuracies in the description of NN-interaction. 

\begin{table}
\caption{ANCs and SFs of proton decay channels of low-lying states of  $^{21}$Na.}
\begin{tabular}{|c|c|c|c|c|}
\hline\hline
J$^{\pi}$ & E$_p$ & l(S) & $A_{th}^{l,J_c}$ (fm$^{-1/2}$)  &  SF$_{th}^{l,J_c}$  \\
\hline
3/2$^{+}_{1}$  & -2.431 & 2(1/2) & 0.352 $\pm$ 0.056  &  0.0168 $\pm$ 0.0018  \\
\hline
5/2$^{+}_{1}$  & -2.099 & 2(1/2( & 1.288 $\pm$ 0.196  &  0.7174 $\pm$ 0.0406  \\
\hline
7/2$^{+}_{1}$  & -0.715 & 4(1/2) & (1.59 $\pm$ 0.3) $\cdot$ 10$^{-3}$  &  (5.82 $\pm$ 0.6) $\cdot$ 10$^{-4}$  \\
\hline
1/2$^{+}_{1}$  &-0.0071 & 0(1/2) & (7.858 $\pm$ 0.252) $\cdot$ 10$^{16}$  &  0.7780 $\pm$ 0.0115  \\
\hline
\end{tabular}
\end{table} 

The same quantities were previously studied and presented in Ref. \cite{Mukhamedzhanov}. The ANCs of $^{21}$Na states were extracted from the measured cross section of the $^{20}$Ne($^{3}$He,d)$^{21}$Na reaction in the framework of the DWBA approach in this work. For comparison the values obtained in that paper are also presented in Table 4. 
As the data from the table show, our results of asymptotic normalization coefficients for all states of  $^{21}$Na agree well with the values from Ref. \cite{Mukhamedzhanov}, with the exception of the level 7/2$^{+}_{1}$. But this state has the least influence on the cross-section of the $^{20}$Ne(p,$\gamma$)$^{21}$Na reaction, since 7/2$^{+}_{1}$ is a g-wave state and has a high centrifugal barrier. This significantly reduces the accuracy of the extraction procedure.
The values of SFs agree somewhat worse, but here one must take into account that the values of SFs and ANCs in Ref. \cite{Mukhamedzhanov} were obtained by DWBA analysis of the peripheral reaction $^{20}$Ne($^{3}$He,d)$^{21}$Na. Since this reaction is peripheral, its cross section is more sensitive to the values of ANCs than to the values of the SFs. One cannot fail to notice also that the DWBA analysis is a combined theoretical-experimental approach with a large number of free phenomenological parameters, in particular the parameters of optical potentials of the entrance and exit channels. Moreover, as can be seen from Table 5, for each individual channel its own variant of optical potential was fitted. 
  
\begin{table}
\caption{ANCs and SFs of proton channels of low-lying states of $^{21}$Na from Ref. \cite{Mukhamedzhanov}.}
\begin{tabular}{|c|c|c|c|c|c|}
\hline\hline
J$^{\pi}$ & E$_p$ & pot. & SF$_{exp}^{l,J_c}$ & $A^{2}_{l,J_c}$ (fm$^{-1}$) & $A_{l,J_c}$ (fm$^{-1/2}$) \\
\hline
3/2$^{+}_{1}$  & -2.431 & FV-D0 & 0.0349 & 0.18				    & 0.424\\
\hline
5/2$^{+}_{1}$  & -2.099 & FV-D1 & 0.4093 & 2.33				    & 1.526 \\
\hline
7/2$^{+}_{1}$  & -0.715 & FV-D2 & 0.0343 & 8.76$\cdot$10$^{-5}$ & 9.359$\cdot$10$^{-3}$\\
\hline
1/2$^{+}_{1}$  &-0.0071 & FV-D3 & 0.6290 & 6.87$\cdot$10$^{33}$ & 8.288$\cdot$10$^{16}$ \\
\hline
\end{tabular}
\end{table}   
  
One of the basic mechanisms of the $^{20}$Ne(p, $\gamma$)$^{21}$Na reaction is the resonant capture of proton by subthreshold state 1/2$^{+}_{1}$ with subsequent M1- or E2-transitions to the 3/2$^{+}_{1}$ and 5/2$^{+}_{1}$ states. These processes compete with the decay of the resonance - populated in this manner - back into the proton channel. Therefore, along with calculating the proton width of the subthreshold resonance (\ref{eq15}), it is necessary to perform calculations of the partial widths for these electromagnetic transitions. 

As might be expected, the probabilities of both E2 transitions are small, and their contributions can be neglected. Meanwhile, the matrix elements for M1 transitions are calculated in the NCSM with high precision.    
When using this approach, the width of the M1 transition 1/2$^{+}_{1}$ $\rightarrow$ 3/2$^{+}_{1}$ is (0.168 $\pm$ 0.007) eV. In other words, the reduced width of this transition takes the value $B(M1)$ =  0.565 $\pm$ 0.023 W.u. The width of the M1 transition agrees very well with the width used in paper \cite{Mukhamedzhanov} -- 0.16 $\pm$ 0.04 eV, but somewhat contradicts the data from \cite{data-21na} -- 0.91 W.u. (0.3 eV) 

\begin{table}
\caption{Widths of M1, E1 and E2 transitions in $^{21}$Na. }
\begin{tabular}{|c|c|c|c|}
\hline\hline
J$^{\pi}_{i}$  $\rightarrow$ J$^{\pi}_{f}$ & $\Delta$ E & $\Gamma_{M1,E1,E2}$ (eV)  & $B_{M1,E1,E2}$ (W.u.)  \\
\hline
1/2$^{+}_{1}$ $\rightarrow$ 3/2$^{+}_{1}$, M1 & 2.425 &  (1.677 $\pm$ 0.067) $\cdot$ 10$^{-1}$ & 0.565 $\pm$ 0.023 \\
\hline
1/2$^{+}_{1}$ $\rightarrow$ 3/2$^{+}_{1}$, E2 & 2.425 &  (2.340 $\pm$ 0.198) $\cdot$ 10$^{-4}$ & 1.028 $\pm$ 0.087 \\
\hline 
1/2$^{+}_{1}$ $\rightarrow$ 5/2$^{+}_{1}$, E2 & 2.093 &  (2.200 $\pm$ 1.3) $\cdot$ 10$^{-5}$ & 0.215 $\pm$ 0.138 \\
\hline
1/2$^{-}_{1}$ $\rightarrow$ 3/2$^{+}_{1}$, E1* & 2.798 &  4.935  $\cdot$ 10$^{-4}$ & 3.15 $\cdot $ 10$^{-5}$ \\
\hline 
1/2$^{-}_{1}$ $\rightarrow$ 1/2$^{+}_{1}$, E1* & 0.373  & 3.410 $\cdot$ 10$^{-5}$ & 9.23  $\cdot $ 10$^{-4}$ \\
\hline
\end{tabular}
* - for E1 transitions we provide only averaged values.
\end{table}   

Electromagnetic E1 transitions connect states of different parity. For such a case the convergence of the calculations is significantly worse than that of M1 and E2 ones even for transitions in p-shell nuclei. Consequently, taking into account, in addition, the aforementioned insufficient reliability of the wave functions obtained for negative-parity states of sd-shell nuclei, we can provide only a rough ordinal estimate for the width of the E1 transitions basing on the procedure of  averaging the results obtained with the largest possible values of N$^*_{max}$ and various $\hbar\omega$. 

Ab initio calculation of the fragmentation widths of negative parity states of sd-shell nuclei into nucleon and cluster channels is a significantly more difficult task than calculating asymptotic normalization coefficients, due to the impossibility of achieving satisfactory convergence within the basis dimensions currently attainable. In the case under discussion, the CCOFM approach yielded an estimate for this quantity, albeit one with rather low precision - (2.2 $\pm$ 1.3) $\cdot$ 10$^{-2}$ eV.  For $\hbar \omega$ value with the best convergence of TBE the width is 1.77 $\cdot$ 10$^{-2}$ eV. These estimates are more or less close to the experimental value for the total width of the $1/2^{-}_{1}$ state in $^{21}\text{Na}$, which is $5.0 \times 10^{-2}$ eV (13 fs), whereas the aggregate width for electromagnetic transitions from this state (see Table 5) is two orders of magnitude smaller.

\section{Analysis of astrophysical S-factor of radiative proton capture by $^{20}$Ne}  

The methodology for calculating radiative capture cross-sections developed in our previous works \cite{our-8Bp, our-7Bep} has been applied to compute the cross-section of radiative proton capture by $^{20}$Ne. 

This reaction is quite complex and consists of a series of processes. It includes the process of direct capture to the ground state 3/2$^{+}_{1}$ of $^{21}$Na, as well as direct captures to bound states 5/2$^{+}_{1}$, 7/2$^{+}_{1}$ and 1/2$^{+}_{1}$ followed by gamma-ray cascades to the ground state. In addition, the weakly bound state 1/2$^{+}_{1}$ manifests itself as a subthreshold resonance, where resonant proton capture occurs, followed by gamma-ray transitions to 3/2$^{+}_{1}$ and 5/2$^{+}_{1}$ states.

The contribution of proton radiative capture to the 7/2$^{+}_{1}$ state is very small and can be neglected in obtaining astrophysical S-factor and reaction rate both due to the small value of the SF and the large value of the orbital angular momentum. 

The 1/2$^{-}_{1}$ resonance is very narrow; according to data from \cite{data-21na} its half-life is 13 fs (5.0 $\cdot$ 10$^{-2}$ eV) -- For this reason, it is not shown in the subsequent figures. At this resonance, an internal proton capture occurs, followed by gamma-transitions to the bound states of $^{21}$Na. Despite the small width, this resonance makes a noticeable contribution to the rate of radiative proton capture by $^{20}$Ne at temperatures from 0.1 GK. 

Although several gamma quanta may be emitted in these processes, the subsequent gamma transitions occur between bound states of the final nucleus; therefore, we take the contribution of all these processes into account when studying the $^{20}$Ne(p, $\gamma_1$)$^{21}$Na reaction.  

We neglect contributions from 2$\gamma$ processes, such as direct radiative capture into the 1/2$^{-}_{1}$ resonance, followed by gamma transitions to the bound states -- due to their insignificance. Various data, including our own estimates (see bellow), show that the proton channel is the primary decay mode for this resonance.

Figure 1 presents the astrophysical S-factor of the radiative proton capture reaction $^{20}$Ne(p, $\gamma$)$^{21}$Na to the subthreshold states 3/2$^{+}_{1}$, 5/2$^{+}_{1}$ and 1/2$^{+}_{1}$ as well as known experimental data \cite{data-1975,data-2018}. The left panel shows the total astrophysical S-factor of $^{20}$Ne(p, $\gamma$)$^{21}$Na, the S-factor of the capture to the ground state 3/2$^{+}_{1}$, accounting for both direct capture to this state and resonant capture via 1/2$^+_1$ subthreshold resonance. Also, the S-factor for the direct capture to the 1/2$^+_1$ bound state and the S-factor for capture to the ground state excluding the contribution from the 1/2$^+_1$ subthreshold resonance are presented there. The right panel presents the astrophysical S-factor for capture to the 5/2$^+_1$ bound state together with the respective experimental data. The cross-section of this process at energies above 100 keV is determined by capture to the subthreshold resonance 1/2$^{+}_{1}$, and at energies below 100 keV -- by capture to the ground state 3/2$^{+}_{1}$. Moreover, capture to the level 3/2$^{+}_{1}$ everywhere over the entire studied energy range is determined by the resonance mechanism via the subthreshold resonance 1/2$^{+}_{1}$ and subsequent M1 transition to the ground state 3/2$^{+}_{1}$. Direct radiative capture to the ground state 3/2$^{+}_{1}$ can be neglected up to energy of 0.5 MeV. The contribution of radiative capture to the level 5/2$^{+}_{1}$ is small in the entire energy range and even at energies above 1 MeV does not exceed 10\%.

The most detailed measurements of the cross-section of the reaction $^{20}$Ne(p, $\gamma$)$^{21}$Na are presented in Refs. \cite{data-1975, data-2018}. Cross-sections for radiative capture to the states 3/2$^{+}_{1}$ and 1/2$^{+}_{1}$ obtained in this work are in excellent agreement with the experimental data from \cite{data-1975} throughout the entire investigated energy range, but sharply contradict the data from \cite{data-2018}. The computations of radiative capture to the level 5/2$^{+}_{1}$ contradict the data demonstrated in both \cite{data-2018} and in \cite{data-1975}, but, as noted above, this process nowhere determines the essential part of cross-section of the $^{20}$Ne(p,$\gamma$)$^{21}$Na reaction.

\begin{center}
\begin{figure*}

\includegraphics[scale = 0.77]{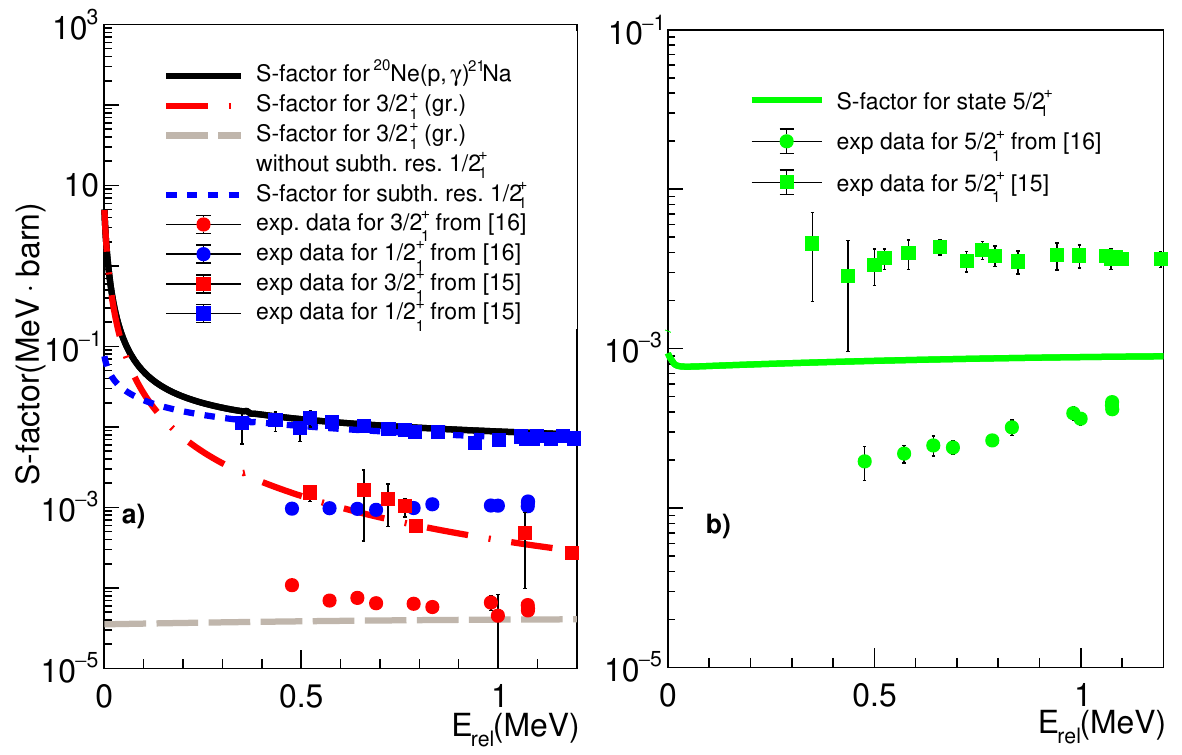}
\caption{(Color online). Astrophysical S-factors of the radiative proton capture reaction  $^{20}$Ne(p, $\gamma$)$^{21}$Na to the subthreshold states 3/2$^{+}_{1}$, 1/2$^{+}_{1}$ (a) and 5/2$^{+}_{1}$ (b).} \label{fig1}
\end{figure*}
\end{center}

The results of performed studies of asymptotic characteristics presented in Table 4 agree well with the DWBA analysis results from \cite{Mukhamedzhanov} which are also presented in this table.  Using the latter quantities we have computed the astrophysical S-factors of the radiative proton capture reaction $^{20}$Ne(p, $\gamma$)$^{21}$Na to the ground state 3/2$^+_1$ and bound state 1/2$^+_1$, since it is precisely these that determine the overall S-factor of $^{20}$Ne(p, $\gamma$)$^{21}$Na process. These values are presented in Figure 2. As can be seen from the graph, the results from \cite{Mukhamedzhanov} fully reproduce astrophysical S-factors presented in Figure 1. Therefore, the results we obtained can be considered a very solid confirmation of the DWBA analysis performed in Ref. \cite{Mukhamedzhanov}. On the other hand, the good agreement in the energy dependence of the astrophysical S-factor -- both with the experimental results presented in \cite{data-1975} and with calculations based on data from \cite{Mukhamedzhanov} -- demonstrates the broad prospects for applying the CCOFM in nuclear astrophysics problems.

It can be seen that the cross-section of radiative proton capture by $^{20}$Ne at energies below 100 keV is determined by resonant capture of the proton through the subthreshold resonance 1/2$^{+}_{1}$, and at energies above 100 keV it is predominantly determined by direct capture of the proton to the same level. The peculiarity of the level 1/2$^{+}_{1}$ is its very small binding energy, which is not precisely determined. In Ref. \cite{Mukhamedzhanov}, the energy of the 1/2$^{+}_{1}$ state was determined to be equal to -7.1 keV, in the NDS tables \cite{data-21na} -- -7.88 keV, in the Tables of Isotopes \cite{toi}: -6.4 keV. For each of the assumed values of the binding energy of the 1/2$^{+}_{1}$ state we recalculated the value of the ANC of the proton decay channel; these ANC values are given in Table 6. The table demonstrates very high sensitivity of the ANC values to the variation of the energy of this state. For all these values we performed studies of the cross-section of radiative proton capture by $^{20}$Ne to the $^{21}$Na states 3/2$^{+}_{1}$ and 1/2$^{+}_{1}$; the cross-section graph of radiative capture on the ground state 3/2$^{+}_{1}$ is given in Figure 3.

\begin{table}
\caption{Value of the ANC for the proton s-wave decay channel of the 1/2$^{+}_{1}$ state as a function of its energy.  }
\begin{tabular}{|c|c|c|c|}
\hline\hline\noalign{\smallskip}
E$_{p}$ & -6.4 keV & -7.1 keV & -7.88 keV \\
\hline
$A_{l,J_c}$ (fm$^{-1/2}$) & 1.432 $\cdot$ 10$^{18}$ & 7.858 $\cdot$ 10$^{16}$ & 5.340 $\cdot$ 10$^{15}$ \\
\hline
\end{tabular}
\end{table}   

\begin{center}
\begin{figure}
\centering
\includegraphics[scale = 0.47]{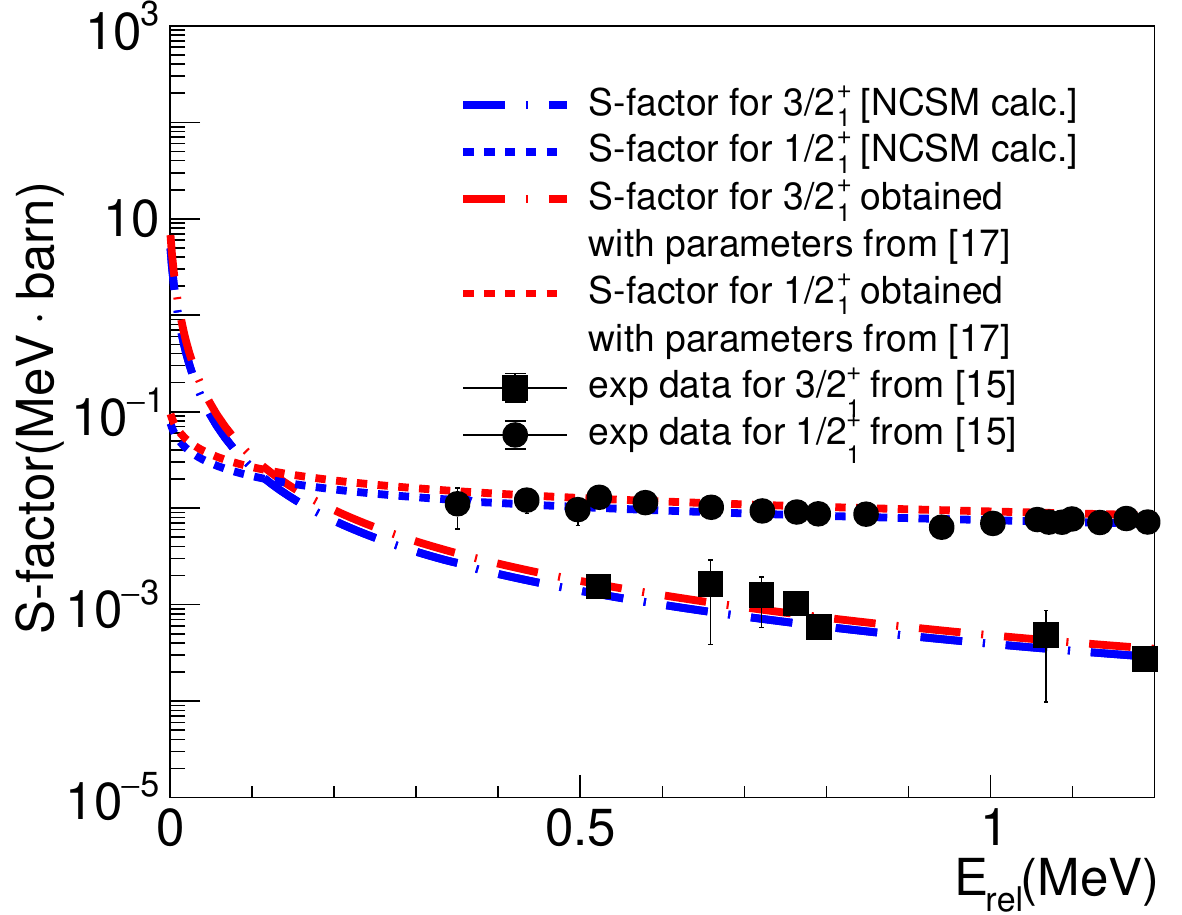}
\caption{(Color online). The values of astrophysical S-factors of the radiative proton capture reaction $^{20}$Ne(p, $\gamma$)$^{21}$Na to 3/2$^{+}_{1}$ and 1/2$^{+}_{1}$ states, obtained using the results from \cite{Mukhamedzhanov} and using NCSM calculations.} \label{fig2}
\end{figure}
\end{center}

\begin{figure}
\centering
\includegraphics[scale = 0.45]{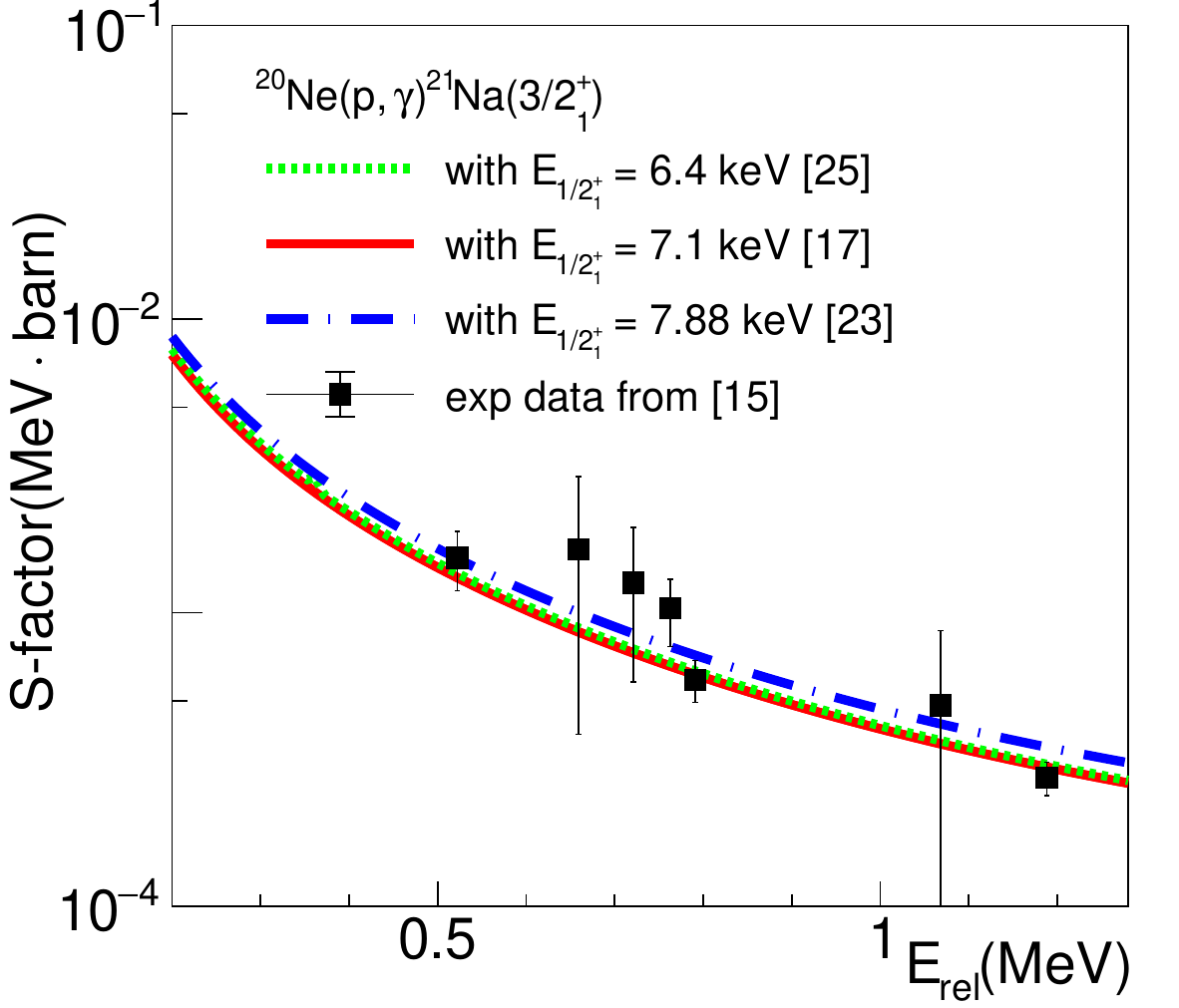}
\caption{(Color online). The astrophysical S-factor of the radiative proton capture reaction $^{20}$Ne(p, $\gamma$)$^{21}$Na dependence on the 1/2$^{+}_{1}$ state proton binding energy.} \label{fig3}
\end{figure}

The low energy area is the most interesting for the astrophysical investigations. The behaviour of the astrophysical S-factor of the radiative proton capture reaction $^{20}$Ne(p, $\gamma$)$^{21}$Na in the low-energy region are demonstrated in Figure 4. This figure presents the results of its calculation in the low-energy region up to 3 keV. Two sources of errors in the theoretical investigations of the radiative capture processes were considered: the incompleteness of the using oscillator basis and, as a consequence, the inaccuracy in the values of ANCs and widths of electromagnetic transitions, and the uncertainty in the value of the binding energy of the level 1/2$^{+}_{1}$. 

As it can be seen from these plots, even a large difference in the ANC values resulting from variations in the binding energy of the 1/2$^{+}_{1}$ state has little effect on the astrophysical S-factor of resonant capture to the 3/2$^+_1$ state; this is because the cross-section of this process is determined mainly by the product $A^{ch, l}W_{-\eta,l+1/2}(2k \rho_{m})$(see (\ref{eq11})) and this product, in turn, depends only on the value of CFF at the matching point, which remains constant. The same effect is observed for the S-factor for direct capture to the bound 1/2$^+_1$ state. Thus, despite the uncertainty in the energy of 1/2$^+_1$ state,  the results of our calculations remain within the framework of strict agreement with the experimental values from Ref. \cite{data-1975}.

\begin{center}
\begin{figure}
\centering
\includegraphics[scale = 0.45]{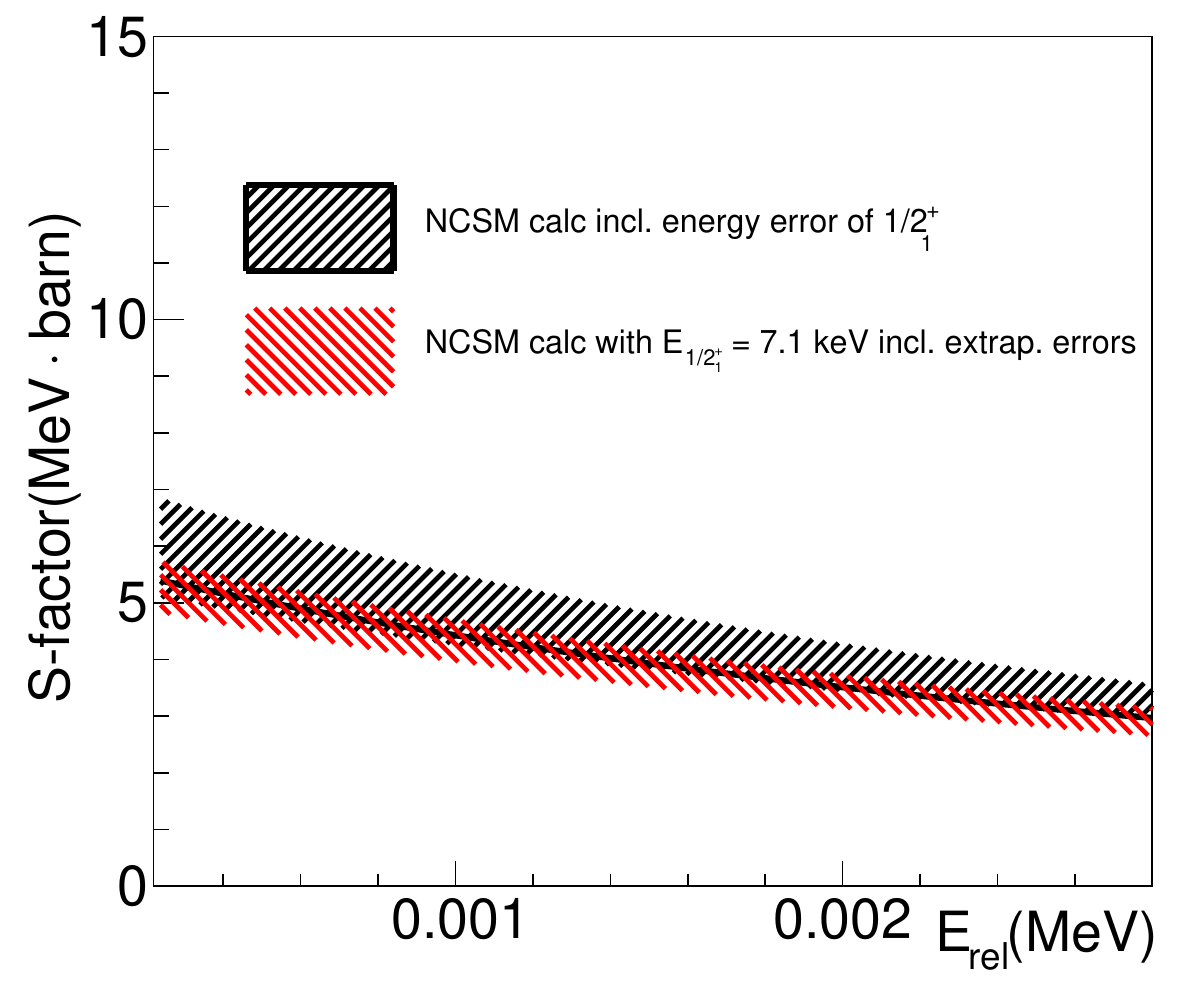}
\caption{(Color online). The deviation of the astrophysical S-factor of the radiative proton capture reaction $^{20}$Ne(p, $\gamma$)$^{21}$Na in the low-energy region appearing due to uncertainties in the energy of the 1/2$^{+}_{1}$ state and the incompleteness of the functional basis.} 
\end{figure} \label{fig4}
\end{center}

The uncertainty in the value of the astrophysical S-factor appearing due to the inaccuracy of the energy value of the 1/2$^{+}_{1}$ state is represented by right hatching, and the uncertainty appearing due to the incompleteness of the oscillator basis -- by left hatching on the Figure 4. As can be seen from these graphs, the error due to the incompleteness of the oscillator basis is significantly smaller than the one appearing due to the inaccuracy of the energy of the level 1/2$^{+}_{1}$, amounting to no more than 40\%. The spread in the values of the binding energy of the 1/2$^{+}_{1}$ state is small and amounts to only 740 eV. But due to the fact that this state is weakly bound, even this level of accuracy in determining the energy leads to striking differences in the ANC values (see Table 6) and noticeable differences in the value of the astrophysical S-factor -- by approximately 25 \%. The accuracy of modern theoretical approaches even in light nuclei is no better than 100 keV, so the value of the energy of the 1/2$^{+}_{1}$ state can be refined only by measuring $\gamma-$spectra of $^{21}$Na. So, new experiments to study the $^{21}$Na spectrum are desirable.

In astrophysics the value of the astrophysical S-factor at zero relative kinetic energy is often used as a quantity characterizing the behavior of a process cross-section at low energies that are inaccessible to measurement under terrestrial conditions. This value was obtained using CCOFM and turned out to be the following:  S$_{201}$(0) = 5271 keV$\cdot$barn. So it is in good agreement with the value from Ref. \cite{Mukhamedzhanov} which is equal to 5900 $\pm$ 1200 keV$\cdot$barn. Thus, our results once again confirm the DWBA analysis conducted by this group.

\section{Estimate of reaction rate of radiative proton capture by $^{20}$Ne}

In problems of stellar evolution, what matters is not so much the cross-section of the nuclear reaction or the astrophysical S-factor, but the nuclear reaction rate $N_{A} \left\langle \sigma v \right\rangle$,  which characterizes the normalized number of interactions occurring per unit of time in a volume unit under the assumption of a Maxwellian particle distribution:

\begin{equation}
N_{A} \left\langle \sigma v \right\rangle = \left( \frac{8}{\pi \mu} \right)^{1/2} \frac{N_A}{(k_B T)^{3/2}} \int_{0}^{\infty} \sigma(E) E e^{-\frac{E}{k_{B} T}} dE,
\label{eq18}
\end{equation}
where $N_A$ and $k_B$ are the Avogadro and Boltzmann constants, respectively.

The tables of these quantities serve as input parameters for codes describing stellar kinetics. The reaction $^{20}$Ne(p, $\gamma$)$^{21}$Na is the first and the slowest one in the Ne-Na cycle and the uncertainties in its reaction rate directly affects the distribution of Ne and Na isotopes in asymptotic giant branch (AGB) stars and in O-Ne supernovae. Figure 5 presents values of the reaction rate up to 0.5 GK. This temperature range completely covers the Ne-Na cycle in AGB stars in the hot bottom burning process (HBB) -- T $<$ 0.1 GK and partially covers the range of the Ne-Na cycle in O-Ne supernovae (T = 0.1 -- 1 GK).

\begin{center}
\begin{figure}
\centering
\includegraphics[scale = 0.45]{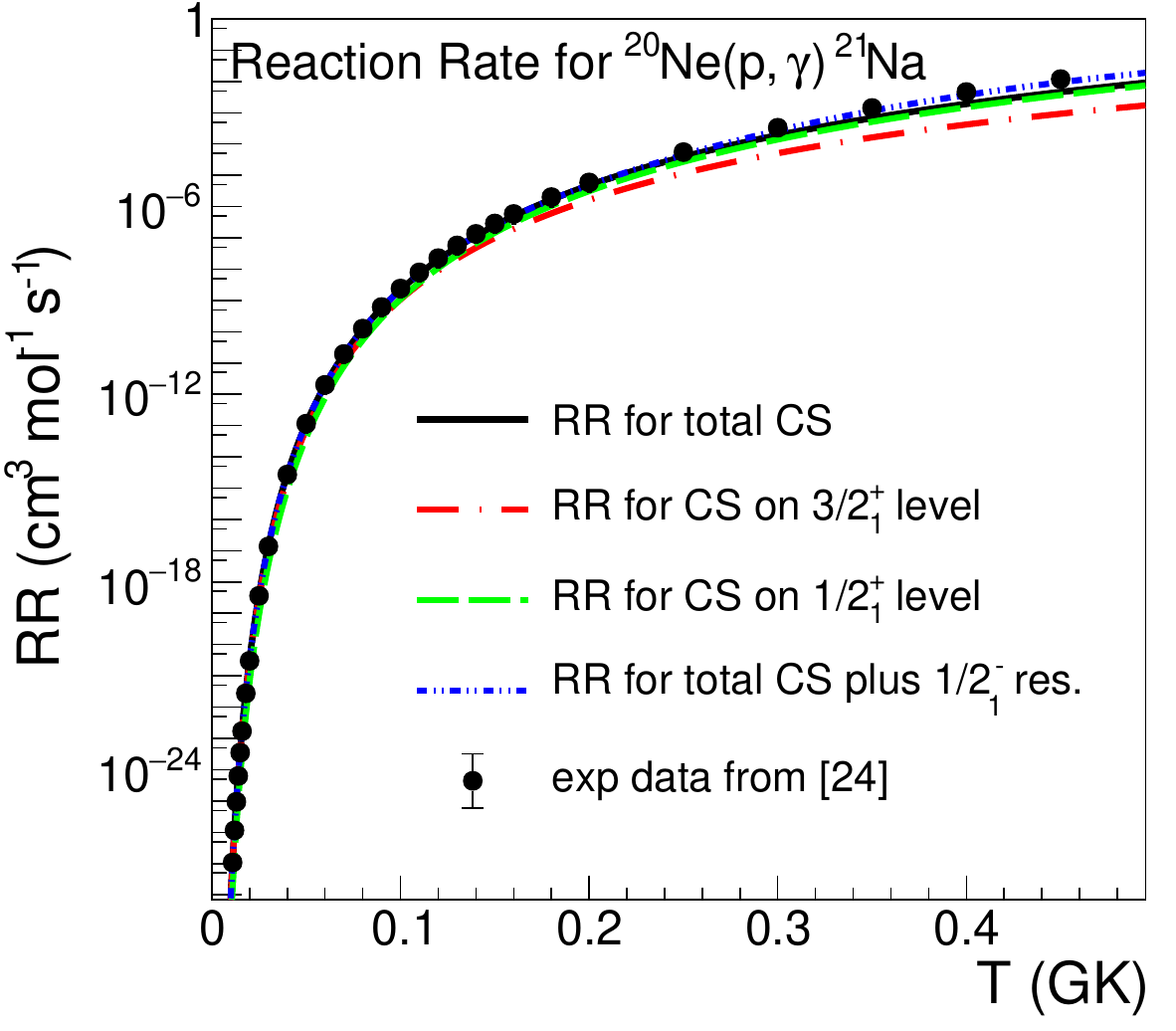}
\caption{(Color online). The reaction rate of $^{20}$Ne(p, $\gamma$)$^{21}$Na process, up to a temperature of 0.5 GK.} 
\end{figure} \label{fig5}
\end{center}

For this reason, estimates of the $^{20}$Ne(p, $\gamma$)$^{21}$Na reaction rate are of great interest. The results presented above for the contribution of direct processes to the cross-section of this reaction make it possible to state with confidence that their contribution to the reaction rate can also be reliably determined. However, the $1/2^{-}_{1}$ resonance, despite being very narrow, nonetheless makes a significant contribution to the proton radiative capture rate. For the resonance reaction mechanism, the integral over the entire energy range of an isolated Breit-Wigner resonance takes the form:

\begin{equation}
\begin{split}
& \int_0^{\infty} \sigma(E) dE  = \pi \frac{\hbar^2}{2 \mu E_{res}} g(J) \cdot \\ & \cdot \int_0^{\infty} \frac{\Gamma_p\Gamma_{\gamma}}{(E-E_{res})^2 + (\Gamma_{tot}/2)^2} dE \approx \frac{2 \pi^2 \hbar^2}{2 \mu E_{res}} \omega_\gamma,
 \label{eq-rs2}
 \end{split}
\end{equation}
where  
\begin{equation}
\omega_\gamma = \frac{g(J)\Gamma_{p}\Gamma_{\gamma}}{\Gamma_{tot}},
 \label{eq-rs}
\end{equation}
g(J)= $(2 \cdot J_{Na} + 1) / ((2 \cdot J_p + 1) \cdot (2 \cdot J_{Ne} + 1))$ is the statistical factor, $\Gamma_{p}$ -- the partial decay width of proton channel, $\Gamma_{\gamma}$ -- the partial decay width of gamma channel,  $\Gamma_{tot}$ = $\Gamma_{p}$ + $\Gamma_{\gamma}$.

The corresponding formula of the strength of a narrow resonance such as $1/2^{-}_{1}$ is included directly in the expression for the reaction rate (\ref{eq18}):

\begin{equation}
\begin{split}
& N_{A} \left\langle \sigma v \right\rangle = \left( \frac{8}{\pi \mu} \right)^{1/2} \frac{N_A}{(k_B T)^{3/2}} \int_{0}^{\infty} \sigma(E) E e^{-\frac{E}{k_B T}} dE + \\
& + \left( \frac{8}{\pi \mu} \right)^{1/2} \frac{h^2 N_A}{\mu (k_B T)^{3/2}} e^{\frac{-E_{res}}{k_B T}} \omega_\gamma.
\label{eq19}
\end{split}
\end{equation}

As indicated above, calculating quantities that involve the wave functions of negative-parity states in the $^{21}$Na nucleus prove to be a challenging task; an accurate solution would require a basis dimension beyond the reach of current supercomputers. This significantly affects the quality of the calculated proton-decay widths for these states -- and, notably, the probabilities of E1 transitions to positive-parity levels -- which are, in turn, components of the expression for the resonance strength $\omega_{\gamma}$. Nevertheless, even rough estimates obtained by us, have some value.

To demonstrate this, let us note the sharp contradictions that exist among the experimental data presented in the literature.

The strength of 1/2$^-_1$ resonance, according to astrophysical data \cite{RR-data}, is equal to (1.1 $\pm$ 0.2) $\cdot$ 10$^{-4}$ eV. Based on this value and the common assumption (see Ref. \cite{data-21na}) that the proton width is small ($\Gamma_p \ll \Gamma_{\gamma}$) one can conclude that $\Gamma_p \approx \omega_\gamma \approx 1.1 \cdot 10^{-4} $eV. To estimate the spectroscopic factor of the proton channel required to obtain a given width, let us use an approximate formula from Ref. \cite{neudat}:

\begin{equation}
\Gamma_p = \Gamma^{o.p.}_p S_{l}^{c_{\kappa}},
\label{eq22}
\end{equation}
where one-particle width is proportional to the penetrability of the potential barrier:

\begin{equation}
\Gamma^{o.p.}_p = \frac{\hbar^2}{\mu \rho_m ^2} \cdot P = \frac{\hbar^2}{\mu \rho_m ^2} \cdot \frac{2 k \rho_m}{F^2_l (\eta, k \rho_m) + G^2_l (\eta, k \rho_m)},  
\label{eq20}
\end{equation}

In the discussed case the value of the penetrability $P$ I rather large and the spectroscopic factor of proton decay channel corresponding to the experimental value of the resonance strength should be approximately equal to 1.2 $\cdot$ 10$^{-6}$ -- which is extremely unlikely for an ordinary low-lying p-wave state. Indeed, such a state typically consists primarily of a single-particle component -- a $^{20}\text{Ne}$ core plus a nucleon in the $pf$-shell-- along with a few "hole" components; its SF for the proton decay channel exceeds 0.1. In this case, therefore, the discrepancy between the measured and expected values spans five orders of magnitude.

There is also another origin of doubt. Based on the known total width of state $1/2^{-}_{1}$, the assumption $\Gamma_p \ll \Gamma_\gamma $ mentioned above, and the branching ratios provided in \cite{data-21na}, one can determine the following absolute probabilities of electromagnetic transitions from this level to lower-lying states. The width and reduced probability for the E1 transition  1/2$^{-}_{1}$ $\rightarrow$ 1/2$^{+}_{1}$ turn out to be 2.81 $\cdot$ 10$^{-2}$ eV (1.06 W.u.). For the E1 transition 1/2$^{-}_{1}$ $\rightarrow$ 3/2$^{+}_{1}$ these values are:  1.68 $\cdot$ 10$^{-2}$ eV (1.51$\cdot$ 10$^{-3}$ W.u.). An anomalously large width was obtained for the M2 transition to the 5/2$^+_1$ state – (5.61 $\cdot$ 10$^{-2}$ eV) (5.49 $\cdot$ 10$^{2}$  W.u.).

At the same time the statistical analysis presented in \cite{rul-sd} show that recommended upper limit (RUL) for E1 transitions in nuclei with A = 21 -- 44 is 0.1 W.u. and RUL for M2 transitions is 5 W.u. Thus, the absolute values of gamma-transitions and even the branching ratios of electromagnetic transitions from 1/2$^{-}_{1}$ are highly questionable.

There is no doubt that the just presented reduced width for the M2 transition 1/2$^{-}_{1}$ $\rightarrow$ 5/2$^+_1$ is incorrect. This error is likely due to the fact that the measurements were performed in the presence of a strong background generated by an intense transition 1/2$^{+}_{1}$ $\rightarrow$ 3/2$^+_1$, which is close in energy(E = 2.425 MeV). It is impossible to explain the unprecedentedly high intensity of the leading E1 transition in this way. Ultimately, a natural conclusion to be drawn from the situation described is that the spectroscopic data significantly overestimate the aggregate width of the gamma transitions. Coupled with a pronounced underestimation of the probability of proton decay from 1/2$^-_1$ state, this points toward the need to seek an alternative pattern of the $^{20}$Ne(p, $\gamma$)$^{21}$Na process.

It is worth noting that in earlier studies \cite{rofs-1975, bini-1989} it was assumed that $\Gamma_p \gg \Gamma_{\gamma}$.  Furthermore, under assumption $\Gamma_p \gg \Gamma_{\gamma}$, with measured total lifetime, resonance strength and branching ratios more reasonable reduced rates of electromagnetic transitions of 1/2$^-$ level were obtained in Ref.\cite{rofs-1975}: for the E1 transition  1/2$^{-}_{1}$ $\rightarrow$ 1/2$^{+}_{1}$ it turns out to be 2.3 $\cdot$ 10$^{-3}$ W.u., for the E1 transition 1/2$^{-}_{1}$ $\rightarrow$ 3/2$^{+}_{1}$ - 3.6 $\cdot$ 10$^{-6}$ W.u., and for M2 transition to the 5/2$^+_1$ state - 1.2 W.u.

The contradictions just presented clearly demonstrate that proving the $\Gamma_p / \Gamma_{\gamma}$ relationship experimentally is a challenging task. Within the framework of an experiment, one can determine the lifetime of a femtosecond resonance \cite{bini-1989}, the strength of this resonance \cite{rofs-1975, masha-2023} and the branching ratios of electromagnetic transitions \cite{rofs-1975, masha-2023}.

Ab initio estimates of the characteristics of the resonant part of the process under discussion, despite their limited accuracy, present a unified and consistent picture. The aggregate width of the gamma transitions turns out to be equal 5.3  $\cdot$ 10$^{-4}$ eV (see Table 5) and the value $\Gamma_p$ for $\hbar \omega$ value with the best convergence of TBE the width is 1.77 $\cdot$ 10$^{-2}$ eV. 
Basing on these quantities one can obtain the following value of the resonance strength $\omega_{\gamma}$ = 5.1 $\cdot$ 10$^{-4}$ eV. 
Given that, in ab initio calculations of probabilities for E1 transitions, deviations from measured values by a factor of five occur even for transitions between levels of p-shell nuclei, it can be concluded that our calculated $\omega_{\gamma}$ values are in qualitative agreement with the experimental ones. 

This result stands in sharp contrast to value derived  from the latest compilations of spectroscopic data \cite{data-21na}.

Thus, the primary and well-substantiated conclusion drawn from the aforementioned estimative calculations is a qualitative one: the experimentally measured strength of the $1/2^-$ resonance can be explained by condition $\Gamma_p \gg \Gamma_{\gamma}$ (i. e. $\Gamma_p \simeq \Gamma_{tot}$) In this context, the specific value of $\Gamma$ does not significantly affect the result; furthermore, the electromagnetic transition probabilities — which determine the value of $\omega_\gamma$ -- differ sharply from those listed in spectroscopic tables, yet they remain within generally accepted limits. So, in the discussed case, the experimental value of $\omega_\gamma$  which is equal to (1.1$\pm$0.2)$\cdot$ 10$^{-4}$ eV determines the same value of $\Gamma_{\gamma}$ with a good precision.

Combining the results of ab initio calculations for the direct proton-capture cross-section on a $^{20}$Ne nucleus with the resonant-capture cross-section — extracted from experimental data and supported by the provided estimates — makes it possible to calculate the total reaction cross-section over a sufficiently wide energy range, thereby determining how the reaction rate varies across the corresponding temperature range. The results of this studies are presented in from Fig. 5 and Fig. 6.

As can be seen from Fig. 5 and Fig. 6, the results of computation of the proton radiative capture rate reproduce well the experimental data \cite{RR-data}. According to our studies, for temperatures below 0.1 GK the reaction rate is determined by radiative capture to the ground state 3/2$^{+}_{1}$, at temperatures from 0.1 to 0.2 GK the reaction rate is predominantly determined by direct capture to the weakly bound state 1/2$^{+}_{1}$ . And only at temperatures above 0.2 GK the reaction rate begin to be determined by the narrow resonance 1/2$^{-}_{1}$.

\begin{center}
\begin{figure}
\centering
\includegraphics[scale = 0.45]{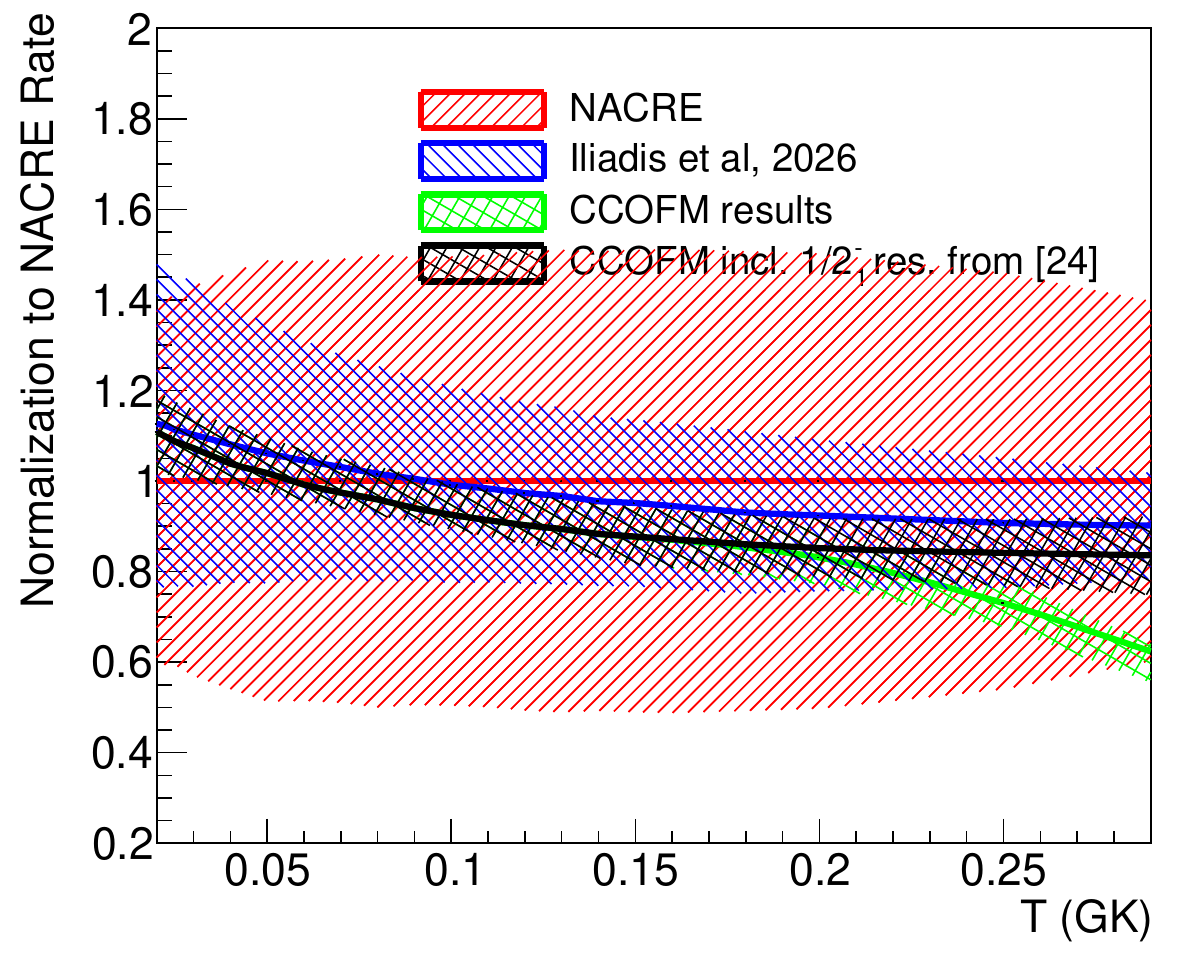}
\caption{(Color online). The contribution of the narrow resonance  1/2$^{-}_{1}$ to the reaction rate of $^{20}$Ne(p, $\gamma$)$^{21}$Na.} 
\end{figure} \label{fig6}
\end{center}

\begin{table}
\caption{Calculated Reaction Rates for $^{20}$Ne(p,$\gamma$)$^{21}$Na }
\begin{tabular}{|c|c|c|c|}
\hline\hline\noalign{\smallskip}
T(GK) & Low & Median & High  \\
\hline
0.011 & 1.09 $\cdot$ 10$^{-27}$  & 1.19 $\cdot$ 10$^{-27}$ & 1.29 $\cdot$ 10$^{-27}$ \\
0.012 & 1.22 $\cdot$ 10$^{-26}$  & 1.32 $\cdot$ 10$^{-26}$ & 1.43 $\cdot$ 10$^{-26}$ \\
0.013 & 1.01 $\cdot$ 10$^{-25}$  & 1.10 $\cdot$ 10$^{-25}$ & 1.19 $\cdot$ 10$^{-25}$ \\
0.014 & 6.69 $\cdot$ 10$^{-25}$  & 7.27 $\cdot$ 10$^{-25}$ & 7.87 $\cdot$ 10$^{-25}$ \\
0.015 & 3.69 $\cdot$ 10$^{-24}$  & 4.01 $\cdot$ 10$^{-24}$ & 4.34 $\cdot$ 10$^{-24}$ \\
0.016 & 1.76 $\cdot$ 10$^{-23}$  & 1.91 $\cdot$ 10$^{-23}$ & 2.07 $\cdot$ 10$^{-23}$ \\
0.018 & 2.82 $\cdot$ 10$^{-22}$  & 3.06 $\cdot$ 10$^{-22}$ & 3.31 $\cdot$ 10$^{-22}$ \\
0.020 & 3.07 $\cdot$ 10$^{-21}$  & 3.33 $\cdot$ 10$^{-21}$ & 3.60 $\cdot$ 10$^{-21}$ \\
0.025 & 3.61 $\cdot$ 10$^{-19}$  & 3.92 $\cdot$ 10$^{-19}$ & 4.24 $\cdot$ 10$^{-19}$ \\
0.030 & 1.35 $\cdot$ 10$^{-17}$  & 1.46 $\cdot$ 10$^{-17}$ & 1.58 $\cdot$ 10$^{-17}$ \\
0.040 & 2.60 $\cdot$ 10$^{-15}$  & 2.82 $\cdot$ 10$^{-15}$ & 3.04 $\cdot$ 10$^{-15}$ \\
0.050 & 1.08 $\cdot$ 10$^{-13}$  & 1.17 $\cdot$ 10$^{-13}$ & 1.26 $\cdot$ 10$^{-13}$ \\
0.060 & 1.83 $\cdot$ 10$^{-12}$  & 1.98 $\cdot$ 10$^{-12}$ & 2.13 $\cdot$ 10$^{-12}$ \\
0.070 & 1.75 $\cdot$ 10$^{-11}$  & 1.89 $\cdot$ 10$^{-11}$ & 2.03 $\cdot$ 10$^{-11}$ \\
0.080 & 1.11 $\cdot$ 10$^{-10}$  & 1.20 $\cdot$ 10$^{-10}$ & 1.30 $\cdot$ 10$^{-10}$ \\
0.090 & 5.35 $\cdot$ 10$^{-10}$  & 5.78 $\cdot$ 10$^{-10}$ & 6.22 $\cdot$ 10$^{-10}$ \\
0.100 & 2.05 $\cdot$ 10$^{-09}$  & 2.22 $\cdot$ 10$^{-09}$ & 2.38 $\cdot$ 10$^{-09}$ \\
0.110 & 6.66 $\cdot$ 10$^{-09}$  & 7.18 $\cdot$ 10$^{-09}$ & 7.72 $\cdot$ 10$^{-09}$ \\
0.120 & 1.88 $\cdot$ 10$^{-08}$  & 2.03 $\cdot$ 10$^{-08}$ & 2.18 $\cdot$ 10$^{-08}$ \\
0.130 & 4.76 $\cdot$ 10$^{-08}$  & 5.13 $\cdot$ 10$^{-08}$ & 5.51 $\cdot$ 10$^{-08}$ \\
0.140 & 1.09 $\cdot$ 10$^{-07}$  & 1.18 $\cdot$ 10$^{-07}$ & 1.27 $\cdot$ 10$^{-07}$ \\
0.150 & 2.34 $\cdot$ 10$^{-07}$  & 2.52 $\cdot$ 10$^{-07}$ & 2.71 $\cdot$ 10$^{-07}$ \\
0.160 & 4.69 $\cdot$ 10$^{-07}$  & 5.05 $\cdot$ 10$^{-07}$ & 5.43 $\cdot$ 10$^{-07}$\\
0.180 & 1.60 $\cdot$ 10$^{-06}$  & 1.72 $\cdot$ 10$^{-06}$ & 1.85 $\cdot$ 10$^{-06}$ \\
0.200 & 4.66 $\cdot$ 10$^{-06}$  & 5.03 $\cdot$ 10$^{-06}$ & 5.42 $\cdot$ 10$^{-06}$ \\
0.250 & 4.22 $\cdot$ 10$^{-05}$  & 4.62 $\cdot$ 10$^{-05}$ & 5.03 $\cdot$ 10$^{-05}$ \\
0.300 & 2.48 $\cdot$ 10$^{-04}$  & 2.77 $\cdot$ 10$^{-04}$ & 3.06 $\cdot$ 10$^{-04}$ \\
0.350 & 1.04 $\cdot$ 10$^{-03}$  & 1.17 $\cdot$ 10$^{-03}$ & 1.31 $\cdot$ 10$^{-03}$ \\
0.400 & 3.30 $\cdot$ 10$^{-03}$  & 3.76 $\cdot$ 10$^{-03}$ & 4.23 $\cdot$ 10$^{-03}$ \\

\hline
\end{tabular}
\end{table}

A number of experimental estimates of the reaction rate of radiative proton capture by $^{20}$Ne have been made. But in our work we compare our studies with astrophysical data tables: the basic one recommended by the Nuclear Astrophysics Compilation of Reactions Rates (NACRE) -- \cite{RR-data}, and the modern one -- the 2025 Evaluation of Experimental Thermonuclear Reaction Rates \cite{Illiadis-2026}. The comparison of our results with them is presented in Figure 6. As can be seen from this graph, the accuracy of the calculation at low temperatures is incomparably higher than experimental estimates even in case of the most modern data tables. The influence of the 1/2$^{-}_{1}$ resonance becomes noticeable at temperatures above 0.2 GK. Using the experimental value of the strength of the 1/2$^{-}_{1}$ resonance leads to a correct and much more accurate results than in \cite{RR-data} also at temperatures close to 0.3 GK. At the same time, our study confirms the median value of the standard estimate of this reaction rate, predicting only $<$ 15\% excess at temperatures below 0.05 GK and $\approx$ 10\% decrease at temperatures around 0.15 GK. Our calculations also show reasonably good agreement with recent experimental estimates \cite{Illiadis-2026}, falling within their error margin while underestimating the reaction rate by 3-9 \% across the entire temperature range. 

The reaction rate values calculated using the CCOFM, incorporating the experimentally determined resonance strength of 1/2$^-_1$ state, are presented in Table 7.

\section{Summary}

The use of the Cluster Channels Orthogonal Functions Method together with NCSM-calculated widths of electromagnetic transitions made it possible for the first time to perform ab initio based studies of the proton radiative capture by sd-shell nucleus -- the  $^{20}$Ne(p, $\gamma$)$^{21}$Na process.

Although studies of $^{20}$Ne and $^{21}$Na within NCSM can be performed only on a limited oscillator basis, which proves insufficient for the convergence of the total binding energies, the values of asymptotic normalization coefficients of the ground and low-lying excited states of $^{21}$Na and widths of electromagnetic M1 and E2 transitions between them show both good convergence and agreement with known data, extracted from experiments. Even the characteristics of narrow resonance of opposite parity 1/2$^{-}_{1}$ turn out to be in in somewhat qualitative agreement with astrophysical data. In addition, our studies provide solid proof that for this femtosecond resonance the proton decay channel width incomparably greater than the total width of electromagnetic transitions. Such a conclusion would be quite difficult to reach based solely on an experimental data that are contradictory to one another, and sometimes even to well-known properties of nuclear systems.

The study showed that in many cases the CCOFM can be used to verify contradictory experimental data. In particular, within the discussed example the obtained results allow one to suggest that the results of the last experiment on measuring the cross-section of radiative proton capture on $^{20}$Ne \cite{data-2018} presented in EXFOR-database turned out to be invalid in the low-energy area.

The important result of this study is that the accuracy of the reaction rate calculations for proton radiative capture $^{20}$Ne(p, $\gamma$)$^{21}$Na in the low-temperature region turned out to be significantly higher than standard experimental estimates. 
The developed method makes it possible not only to obtain cross-sections of radiative capture processes, their corresponding astrophysical S-factors and the reaction rates, but also to analyze the contribution of individual bound states, resonances, at least to the direct radiative capture cross-sections. 

Finally, since the process $^{20}$Ne(p,$\gamma$)$^{21}$Na is the starting and slowest in the Ne-Na cycle, this study makes it possible to noticeably refine the distributions of Ne and Na isotopes in the HBB process in the AGB stars.

\vspace{5mm}

\section*{Acknowledgments}

This research was funded by Russian Science Foundation (project No. 25-22-00651), https://rscf.ru/project/25-22-00651/.

\end{document}